\documentclass[11pt,a4paper]{article}

\usepackage[T1]{fontenc}
\usepackage[utf8]{inputenc} 
\usepackage{graphicx}
\usepackage{amsmath,amssymb}
\usepackage{cite}
\usepackage[colorlinks=true,linkcolor=blue,citecolor=blue,urlcolor=blue]{hyperref}
\usepackage{orcidlink}
\usepackage{QCDEX2026}

\begin{document}

\noindent\includegraphics[width=0.4\textwidth]{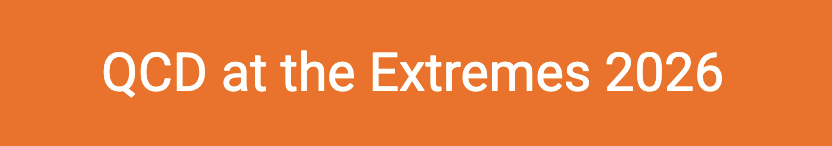}\par
\vspace{0.6em}
\begin{center}
  {\LARGE\bfseries Charged to neutral Kaon imbalance in nuclear collisions\par}
  \vspace{0.8em}
  {\large
    Martin Rohrmoser$^{1,*}$\orcidlink{0000-0003-2311-832X}
    \quad and\quad Francesco Giacosa$^{1}$\orcidlink{0000-0002-7290-9366}\par}
  \vspace{0.5em}
  {\small
    $^{1}$Institute of Physics, Jan Kochanowski University, Kielce, Poland\par}
  \vspace{0.35em}
  {\small $^{*}$Corresponding author: \href{mailto:martin.rohrmoser@ujk.edu.pl}{martin.rohrmoser@ujk.edu.pl}\par}
  \vspace{0.35em}
  {\small\itshape refereed by the conveners of QCDEX2026\par}
\end{center}
\vspace{0.5em}

\begin{abstract}
Nuclear collisions exhibit on average a larger production of charged Kaons as compared to neutral Kaons, corresponding to an isospin imbalance. In order to better isolate possible isospin-symmetry violations within a quark-recombination model, we study a function of kaon multiplicities that accounts for the isospin imbalances
in the initial state of colliding ions. With this approach, isospin-symmetry violation is confirmed at the 6-sigma level in the case of heavy-ion collisions.
Then, we predict ratios of other possible isospin imbalances in nuclear collisions.
\end{abstract}


\section{Introduction}
Starting from the discovery of the neutron at virtually the same mass as the proton, it was found that within strong interactions particles conserve the property of isospin. 
In analogy to spin, strongly interacting particles obey a symmetry given by an $SU(2)$ group. 
Thus, strongly interacting particles appear as member of isospin multiplets with a particular total isospin $I$ and isospin projection $I_z$. Both of these quantities, $I$ and $I_z$, were found to be well conserved within strong interactions. 
An example for isospin $I=\tfrac{1}{2}$ is the nucleon as a doublet consisting of the proton with $I_z=\tfrac{1}{2}$ and the neutron with $I_z=-\tfrac{1}{2}$. 
Other examples for isospin doublets are given by the $K^+$ and $K^0$ kaons as well as by the $K^-$ and $\bar{K}^0$ kaons.
A consequence of isospin conservation is invariance of processes under the exchange of all isospin projections $I_z$ with $-I_z$, and vice versa, which is called charge-symmetry transformation $C_I$.
It follows then for isospin-symmetric systems, i.e.: with $I_z=0$, that for the multiplicities of produced kaons, averaged over multiple events, one expects 
    \begin{align}
    \left\langle K^+\right\rangle=\left\langle K^0\right\rangle\,,&&\left\langle \bar{K}^0\right\rangle=\left\langle K^-\right\rangle\,.
    \end{align}
For nuclear collisions, one can define the ratio
\begin{equation}
R_{K}=\frac{\left\langle K^{+}\right\rangle +\left\langle K^{-}\right\rangle
}{\left\langle K^{0}\right\rangle +\left\langle \bar{K}^{0}\right\rangle
}=\frac{\left\langle K^{+}\right\rangle +\left\langle K^{-}\right\rangle
}{2\left\langle K_{S}^{0}\right\rangle }\,,%
\end{equation} 
where $2\langle K_{S}^{0}\rangle=\langle K^{0}\rangle+\langle \bar{K}^{0}\rangle$.
For nuclear collisions that are isospin symmetric, i.e. where the colliding nuclei contain the same number of protons and neutrons, one therefore expects $R_k=1$.

However, experiments by NA61/SHINE studied Ar-Sc collisions at $\sqrt{s_{\rm NN}}=11.9$~GeV and found 
\begin{equation}
R_K = 1.184 \pm 0.061\,
\end{equation}
in significant disagreement with $R_K=1$~\cite{NA61SHINE:2023azp}. 
This discrepancy is also confirmed by several other experiments for nuclear collisions with charge to mass number ratios $Q/A$ within the range $0.39<Q/A\leq 0.5$~\cite{NA61SHINE:2023azp,Gazdzicki:2026bby}.
\section{Formalism and methods}
In order to better distinguish isospin imbalances within the nuclei before the collisions from isospin imbalances in the produced kaons, we use a Quark Recombination model first formulated by~\cite{Bonesini:2001iz,N.Doble1990,Wachsmuth}.
This model assumes a number of pre-existing up and down constituent quarks $n_u$ and $n_d$ before the collision. 
In addition constituent quark anti-quark pairs are produced from the vacuum, labelled here as $\alpha$, $\beta$, and $\gamma$ for the up, down and strange constituents respectively. 
Consequently, the number of total constituents after the collision results as
\begin{equation}
n_{tot}=n_{u}+n_{d}+2\alpha+2\beta+2\gamma\,.
\end{equation}
The probability for randomly selecting a certain type of constituent after the collision is given by simple quark/anti-quark counting as
    \begin{align}
            p(u)&=\frac{n_{u}+\alpha}{n_{tot}}\,,&p(\bar{u})&=\frac{\alpha}{n_{tot}}\,,\\
            p(d)&=\frac{n_{d}+\beta}{n_{tot}}\,,&p(\bar{d})&=\frac{\beta}{n_{tot}}\,,\\
            p(s)&=\frac{\gamma}{n_{tot}}\,,&p(\bar{s})&=\frac{\gamma}{n_{tot}}\,.
    \end{align}
Within the quark-recombination model the probability to obtain a certain type of meson is proportional to the probability to randomly select the corresponding constituent quark, times the probability to randomly select the corresponding anti-quark. 
For the average numbers of kaons one obtains therefore:
    \begin{align}
    \langle K^{+}\rangle&\propto n_{u}\gamma+\alpha\gamma\,, &\langle K^{-} \rangle&\propto \alpha\gamma\,,\\
\langle K^{0}\rangle  &  \propto n_{d}\gamma+\beta\gamma\,,&\langle\bar{K}^{0}\rangle&\propto \beta\gamma\,,
\end{align}
which yields
    \begin{equation}
R_{K}= \frac{\left\langle K^{+}\right\rangle +\left\langle K^{-}\right\rangle
}{2\left\langle K_{S}^{0}\right\rangle} 
 = \frac{n_{u}+2\alpha}{n_{d}+2\beta}\,.
\label{eq:rk}
\end{equation}
It is therefore evident that, within the quark recombination model, $R_K=1$ is only possible if both the production of constituent quark anti-quark pairs from the vacuum is isospin symmetric, i.e. $\alpha=\beta$, and the isospin imbalance for the pre-existing quarks vanishes, i.e. $n_u=n_d$. For nuclear collisions the latter condition implies that the same number of protons and neutrons participate in the collision. It was our aim to find a function that reduces to unity in case that $\alpha=\beta$ for any type of nuclear collision. 
Generalizing earlier work by Stepaniak and Pszczel~\cite{Stepaniak:2023pvo} for the case of proton proton collisions we found the following function~\cite{Giacosa:2025ynn}
\begin{equation}
\tilde{R}_{K}=R_{K}+\left(  \frac{1-2\frac{Q}{A}}{1+\frac{Q}{A}}\right)
\frac{\left\langle K^{+}\right\rangle -\left\langle K^{-}\right\rangle
}{2\left\langle K_{S}^{0}\right\rangle }=\frac{n_{d}+2\alpha}{n_{d}+2\beta}\,,
\label{eq:rktilde}
\end{equation}
which by construction reduces to $\tilde{R}_{K}=1$ for isospin symmetric quark anti-quark pair production, provided that the quark recombination model is valid. 
\section{Results}
\begin{figure}
    \includegraphics[width=0.8\textwidth]{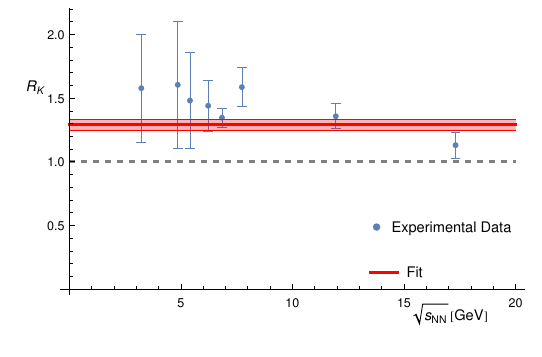}
    \caption{Experimental data for $R_K$, Eq.~(\ref{eq:rk}) from proton-proton collisions together with a least squares fit to a constant.}
    \label{fig1}
    \end{figure}

The main results constitute least square fits to experimental data for $R_K$ and $\tilde{R}_{K}$ for proton-proton and heavy ion collisions. Fig.~\ref{fig1} shows experimental data~\cite{Gazdzicki:1996pk,Stepaniak:2023pvo,Gazdzicki:1991ih,NA61SHINE:2024eqz,Acharya2022,NA61SHINE:2017fne}
 for $R_K$ from proton-proton collisions together with a least squares fit to a constant. The resulting fit, $R_K=1.29\pm 0.042$, is consistent with a constant value, however clearly incompatible with $R_K=1$.
	\begin{figure}
    \includegraphics[width=0.8\textwidth]{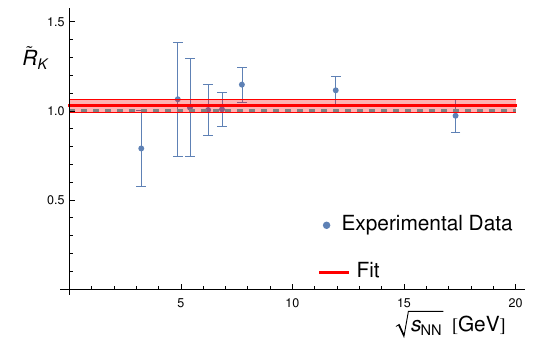}
     \caption{Experimental data for $\tilde{R}_K$, Eq.~(\ref{eq:rktilde}) from proton-proton collisions together with a least squares fit to a constant. The dashed line corresponds to the isospin-symmetric case.}
    \label{fig2}
    \end{figure}  
Fig.~\ref{fig2} shows the experimental data for $\tilde{R}_{K}$ from proton-proton collisions, together with a least squares fit to a constant. 
The value of the fit is $\tilde{R}_K=1.030\pm 0.038$ with an optimal $\chi^2$ value of $\chi^2_{min} = 5.64$. 
As can be seen in Fig.~\ref{fig2} is compatible with a constant: The corresponding probability for a worse fit was calculated as $p(\chi^2 > 5.64) = 0.69$. 
We also tested the hypothesis, whether the fit is compatible with $\tilde{R}_{K}=1$. In this case we obtained a $\chi^2$ value of $\chi^2(y=1) = 6.270$ and the corresponding probability for a worse fit as $p(\chi^2 > 6.270) = 0.71$. Thus, the possibility that $\tilde{R}_{K}=1$ cannot be excluded.

\begin{figure}
    \includegraphics[width=0.8\textwidth]{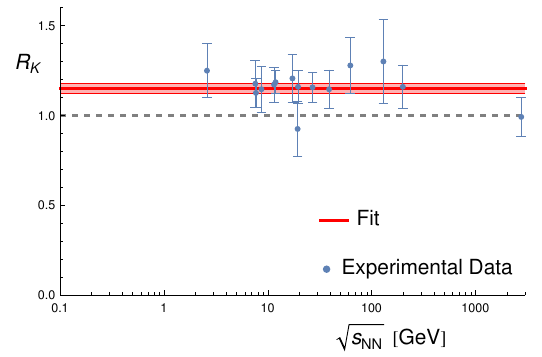}
\caption{Experimental data for $R_K$, Eq.~(\ref{eq:rk}) from heavy ion collisions together with a least squares fit to a constant.}
\label{fig3}
\end{figure}

Fig.~\ref{fig3} shows experimental data for $R_K$ from heavy ion collisions~\cite{NA61SHINE:2023azp}
together with a least squared fit to a constant. The resulting fit, $R_K= 1.152 \pm 0.027$, is compatible with a constant, but incompatible with $R_K=1$ as can be seen in Fig.~\ref{fig3}. 
\begin{figure}
    \includegraphics[width=0.8\textwidth]{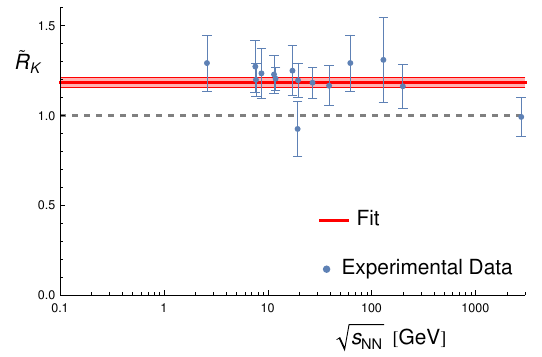}
     \caption{Experimental data for $\tilde{R}_K$, Eq.~(\ref{eq:rktilde}) from heavy-ion collisions together with a least squares fit to a constant. The dashed line corresponds to the isospin-symmetric case.}
\label{fig4}
\end{figure}

Fig.~\ref{fig4} shows the experimental data for $\tilde{R}_{K}$ from heavy-ion collisions, together with a least squares fit to a constant. The obtained value for the fit $\tilde{R}_K=1.185\pm 0.029$ is compatible with the previously found value $R_K= 1.152 \pm 0.027$. 
However, the fit in Fig.~\ref{fig4} is visibly incompatible with $\tilde{R}_{K}$. 
The corresponding $\chi^2$ value was obtained as $\chi^2(y=1) = 50.3$, which results in a probability of $p(\chi^2 > 50.3) = 1.1\,10^{-5}$ to obtain a worse fit. Therefore, the possibility that $\tilde{R}_K=1$ for heavy ion collisions. 

We deduce from the fits for $\tilde{R}_K$ that an isospin symmetric production of quark anti-quark pairs is possible for proton-proton collisions. However, such an isospin symmetric pair production is incompatible with the fits for $\tilde{R}_K$ from heavy-ion collisions. The reasons for the different behaviors within proton-proton and heavy ion collisions are still unclear.

Nevertheless, it is possible to estimate the ratios of other types of hadrons produced within heavy ion collisions. 
We assume that the ratio of produced up-quarks from the vacuum over the number of pre-existing up-quarks behaves as a power law of the collision energy  
\begin{equation}
x=\frac{\alpha}{n_u}=\lambda(\sqrt{s_{NN}})^\kappa\,,
\end{equation}
where $\lambda$ and $\kappa>0$ are fitting parameters. 
Thus, as $x$ increases with $\sqrt{s_{NN}}$, we can obtain in the high energy limit
\begin{equation}
\tilde{R}_{K}=\frac{1\text{ }+2x\frac{1+Q/A}{2-Q/A}}{1\text{ }+\frac{2x}%
{r}\frac{1+Q/A}{2-Q/A}}\overset{\text{large }\sqrt{s_{NN}}}{\rightarrow}r \,,
\text{ } 
\end{equation}
where $r = \frac{\alpha}{\beta}$. As an estimation for $r$ we use here the value from the fit to $\tilde{R}_K=r=1.185\pm 0.029$.
Analogous predictions for the high energy behaviour of other hadron productions within the quark-recombination model can be found in Tab.~\ref{tab1}. While the $\pi^{+}/\pi^{0}$ ratio is compatible with $\pi^{+}/\pi^{0}=1$, the values for $p/n$ and $\Sigma^{+}/\Sigma^{0}$ should exhibit the same high energy behaviour as $R_K$, while a much larger effect of the order $r^2$ can be expected for $\Sigma^{+}/\Sigma^{-}$. Even larger effects could be expected for the ratio of decuplet hyperons $\Delta^{++}/\Delta^{-}$. However, it is unlikely that such a ratio could be detectable due to the instability of the decuplet hyperons.
\begin{table}
\centering
\begin{tabular}
[c]{|l|l|}\hline
Ratio & Estimated value\\\hline
$R_{K}=\frac{K^{+}+K^{-}}{K^{0}+\bar{K}^{0}}$ & $r=1.185\pm0.029$\\\hline
$p/n$ & $r=1.185\pm 0.029$\\\hline
$\pi^{+}/\pi^{0}$ & $\frac{2r}{1+r^{2}}=0.986\pm0.004$\\\hline
$\Sigma^{+}/\Sigma^{0}$ & $r=1.185\pm0.029$\\\hline
$\Sigma^{+}/\Sigma^{-}$ & $r^{2}=1.404\pm0.068$\\\hline
$\Sigma^{\ast+}/\Sigma^{\ast-}$ & $r^{2}=1.404\pm0.068$\\\hline
$\Delta^{++}/\Delta^{-}$ & $r^{3}=1.664\pm0.120$\\\hline
\end{tabular}
\caption{Predictions for the ratios of average particle numbers for hadrons from several multiplets from the quark recombination model in the high energy limit. Here the value for $r=\alpha/\beta$ was taken from the $\tilde{R}_K$ fit value from heavy-ion collisions.}
\label{tab1}
\end{table}

\section{Summary and outlook}
In order to access the the kaon production in nuclear collisions we proposed within a quark recombination model an alternative function $\tilde{R}_K$  that reduces to $\tilde{R}_K=1$ for the isospin-symmetric quark-antiquark pair production.
In contrast to a simple ratio $R_K$ of the averaged charged to neutral kaon numbers such behaviour is expected for any type of nuclear collision, regardless of the numbers of protons and neutrons participating in the collision.
For both $R_K$ and $\tilde{R}_K$ least squares fits to the experimental data from both proton proton and heavy ion collisions with $Q/A\sim 1/2$. It was found the that the proton-proton collisions are compatible with isospin-symmetric quark-antiquark pair production, while the heavy-ion collisions are not. There is no explanation of the effect yet, however due to the discrepancy between the different collision systems, one can speculate that finite density effects in the collision might play a role. In the high energy limit within a quark recombination model we made predictions for the ratios of the average numbers of particles produced in hadron isospin multiplets. While the $\pi^+/\pi^0$ ratio is expected to be compatible with unity, others, such as the $\Sigma^+/\Sigma^-$ ratio might exhibit large isospin imbalances.
\bibliographystyle{QCDEX2026}
\bibliography{QCDEX2026}

\end{document}